\documentclass[conference]{IEEEtran}
\usepackage{cite}
\usepackage{amsmath,amssymb,amsfonts}
\usepackage{algorithmic}
\usepackage{placeins}
\usepackage{graphicx,booktabs,array}
\usepackage{capt-of}
\usepackage{textcomp,xcolor}
\usepackage{tikz,pgfplots}
\usetikzlibrary{arrows.meta,positioning,fit}
\pgfplotsset{compat=1.18}
\usepackage[hidelinks,pdfusetitle]{hyperref}
\newcommand{\R}{\mathbb{R}}
\newcounter{paperalgorithm}
\newcommand{\hit}{\operatorname{hit}}

\hypersetup{pdfauthor={Yoshifumi Munakata and Yasuhiko Nakashima}}
\begin{document}
\title{Batched Robot Collision Checking on a CGLA}
\author{\IEEEauthorblockN{Yoshifumi Munakata and Yasuhiko Nakashima}
\IEEEauthorblockA{\textit{Nara Institute of Science and Technology (NAIST)}\\
Ikoma, Nara, Japan\\
munakata.yoshifumi.nz5@naist.ac.jp}}
\maketitle
\begin{abstract}
This study presents the first implementation and evaluation of batched robot collision checking on a CPU-Grounded Linear Array (CGLA). We implement this processing on an FPGA prototype of IMAX3, a CGLA-based accelerator. The prototype achieves lower latency than FCL, a CPU-based collision-checking library, and a $1.08\times$ speedup over a custom CPU SIMD implementation using NEON on the Cortex-A72. We also compare a 28 nm ASIC projection of IMAX3 with a custom GPU SIMT implementation using CUDA on the Jetson AGX Orin; the CUDA implementation achieves lower latency and estimated energy consumption. Controlled comparisons of optimizations on the FPGA prototype quantitatively demonstrate the contributions of local-memory data reuse, overlap of transfers and computation, and arithmetic parallelism to accelerating collision checking on a CGLA.
\end{abstract}
\section{Introduction}\label{sec:intro}
Consider a robot tasked with retrieving a ball from a box in an environment containing obstacles. A robot arm's configuration is specified by its joint angles, and its motion can be represented as a trajectory describing how these angles change over time. For a seven-degree-of-freedom (7-DoF) arm, the configuration at time $t$ is a vector $\boldsymbol{q}(t)\in\mathbb{R}^{7}$. Motion planning for this task can therefore be formulated as finding a time series of joint-angle vectors that accomplishes the task while avoiding collisions with obstacles.

The process of finding a joint-angle vector that achieves a target end-effector position and orientation is called inverse kinematics (IK). Established numerical methods for solving IK include damped least squares (DLS) and Jacobian pseudoinverse methods~\cite{aristidou2018}.

These basic formulations aim to reduce the error between the current and target end-effector position and orientation. However, in environments containing obstacles, it is also necessary to satisfy collision-avoidance constraints. Therefore, for each joint-angle vector along candidate trajectories, it is necessary to check whether the corresponding robot-arm geometry intersects any obstacles and to select a trajectory that avoids collisions.

Libraries such as the Flexible Collision Library (FCL) are used to detect collisions between robots and obstacles. FCL takes object shapes and their positions and orientations as input and determines whether the objects collide~\cite{fcl}. One way to represent the input geometry is to approximate objects with a collection of spheres~\cite{osullivan1999}. For example, when a robot arm is approximated by spheres, collision checking at a given joint configuration involves computing the corresponding sphere positions and using FCL to test each sphere for intersection with obstacles.

Motion planning becomes more computationally demanding as problems involve more obstacles, additional joint constraints, or interactions with other robots. In such settings, execution on a single CPU thread may struggle to meet the required latency. This motivates efforts to accelerate computation throughout motion generation through parallel processing. A representative example is cuRobo~\cite{curobo}, which uses GPUs to parallelize kinematics, collision checking, inverse kinematics, geometric path planning, and trajectory optimization.

In particular, collision checking is one component whose workload grows with the demands of motion generation. Increasing the number of candidate trajectories or sampling each trajectory more finely requires collision checks for more joint configurations. These checks can be performed independently, providing opportunities for parallel execution to meet the timing requirements of motion planning. CPU SIMD and GPU approaches have been investigated for this purpose, including vectorized collision checking in VAMP~\cite{vamp} and GPU-parallel collision checking in pRRTC~\cite{prrtc}.

Alongside CPUs and GPUs, dataflow architectures, such as field-programmable gate arrays (FPGAs), systolic arrays, and coarse-grained reconfigurable arrays (CGRAs), offer additional platforms for applying the same operations to independent inputs. The choice of computing platform affects both latency and energy consumption. For robots with limited onboard computing and power budgets, these trade-offs motivate comparing platforms for collision checking.

\begin{figure}[!t]
\centering
\includegraphics[width=\columnwidth]{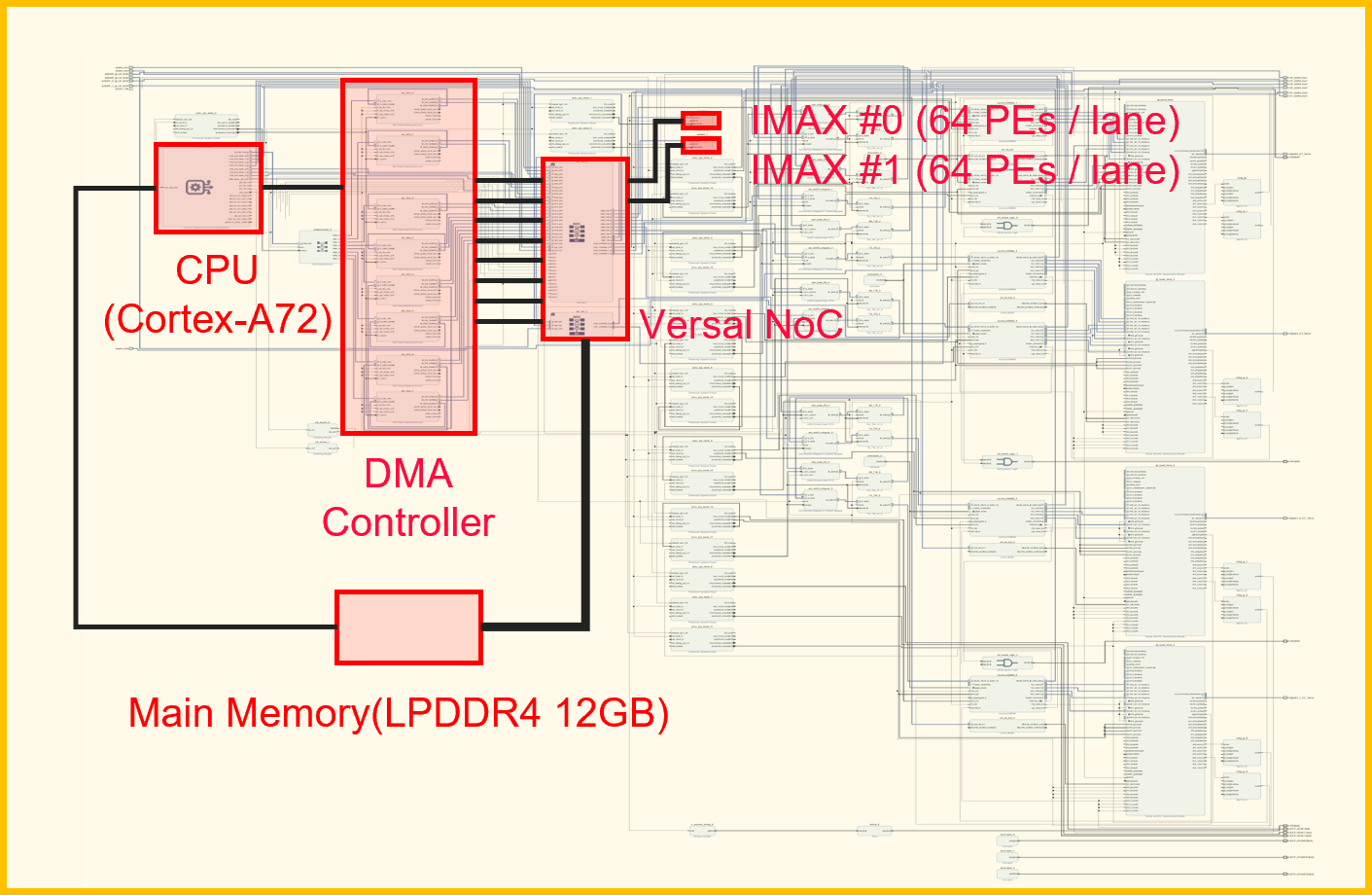}
\caption{IMAX3 prototype on AMD Versal VPK180. A Cortex-A72 host and direct memory access (DMA) controller drive two accelerator lanes.}
\label{fig:system}
\end{figure}

Our long-term objective is to parallelize robot motion planning on a CPU-Grounded Linear Array (CGLA), a type of dataflow architecture. As a step toward this objective, this study implements collision checking between a robot arm (Franka Emika Panda) and obstacles on IMAX3, a CGLA-based accelerator~\cite{imax}. We measure latency on the FPGA prototype implemented on the Versal VPK180 shown in Fig.~\ref{fig:system} and estimate energy consumption using a power model. Based on these measurements, we also project latency and energy consumption for an ASIC implementation of IMAX3. We compare these results with a custom NEON implementation on an edge CPU (Cortex-A72) and a custom CUDA implementation on an edge GPU (Jetson AGX Orin).

\newpage
\noindent\begin{minipage}{\columnwidth}
The contributions are as follows:
\begin{itemize}
\item The first implementation and evaluation of batched robot collision checking on a CGLA, using the IMAX3 accelerator.
\item A comparison with FCL and the NEON and CUDA implementations using FPGA latency measurements, model-based PDP estimates, and a 28 nm ASIC projection. This comparison quantitatively evaluates IMAX3's potential as a collision-checking accelerator for robot motion planning.
\item Controlled comparisons on the FPGA prototype quantifying the contributions of local-memory data reuse, kernel fusion, overlap of transfers and computation, and arithmetic parallelism to reduced latency. These results provide implementation guidance for mapping other applications onto a CGLA.
\end{itemize}
\end{minipage}
\par

\section{Background}\label{sec:background}
\subsection{Shape-Specific Collision Checking}\label{sec:shape-tests}
FCL, a widely used library for collision checking in robotics, selects collision routines according to the combination of object shapes~\cite{fcl}. For robots represented by spheres, Table~\ref{tab:collision-tests} summarizes common shape pairs, example applications, and their geometric intersection conditions.

\suppressfloats[t]
\begin{table}[t]
\caption{Examples of geometric collision tests.}
\label{tab:collision-tests}\centering\small
\setlength{\tabcolsep}{5pt}
\renewcommand{\arraystretch}{1.25}
\begin{tabular}{@{}>{\raggedright\arraybackslash}p{0.34\columnwidth}>{\raggedright\arraybackslash}p{\dimexpr0.66\columnwidth-2\tabcolsep\relax}@{}}\toprule
Shape pair (example) & Collision condition\\\midrule
Sphere--sphere\newline(Robot--robot) & Center distance is at most the sum of the radii.\\[4pt]
Sphere--box\newline(Robot--box) & Distance from the sphere center to the solid box is at most the sphere radius.\\[4pt]
Sphere--cylinder\newline(Robot--can) & Distance from the sphere center to the solid finite cylinder is at most the sphere radius.\\\bottomrule
\end{tabular}
\par\smallskip
\begin{minipage}{\columnwidth}\footnotesize
Distance is zero when the sphere center lies inside the box or cylinder. Contact counts as collision.
\end{minipage}
\end{table}

One approach to accelerating collision checking is to execute the test for a given shape pair across multiple configurations in parallel. For example, VAMP represents robots and obstacles using geometric primitives such as spheres, cylinders, and cuboids, and uses SIMD to evaluate primitive intersection tests across batches of configurations~\cite{vamp}.

Grouping tests by shape pair allows the same operations to be applied repeatedly to many inputs. This structure motivates a CGLA implementation in which arithmetic operations and data flow are configured for each type of test. We therefore organize sphere--box and sphere--cylinder tests as separate kernels, each processing collision checks for many configurations in parallel.

For each configuration, the intersection results between all robot spheres and obstacles are combined by Boolean OR to produce a single collision flag. Each sphere's coordinates can therefore be reused across obstacle tests, while the intermediate results are accumulated into the final flag.

\subsection{CGLA and IMAX3}
\begin{figure*}[!t]
\centering
\includegraphics[width=\textwidth]{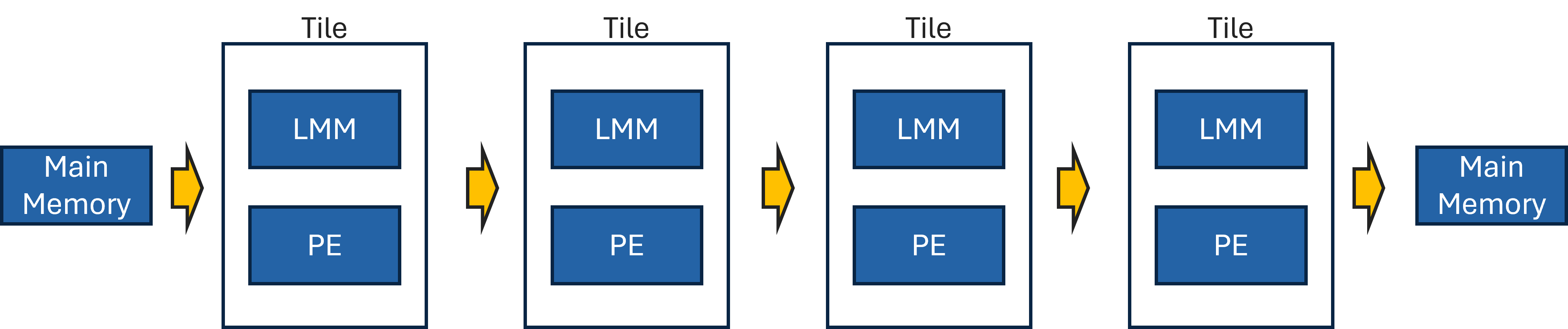}
\caption{Schematic CGLA datapath. The left and right Main Memory blocks represent the same host memory.}
\label{fig:cgla-concept}
\end{figure*}

Coarse-grained reconfigurable arrays (CGRAs) execute computations by configuring operations on multiple processing elements (PEs) and the data paths between them. CGLA is a type of CGRA that fixes the interconnection structure to a linear array~\cite{imax}. As shown in Fig.~\ref{fig:cgla-concept}, each tile contains a PE and a local memory module (LMM). The PE performs arithmetic and logical operations, while the LMM stores inputs and intermediate results.

Computation is organized by assigning operations and data transfers to the tiles. Feeding successive inputs into the configured array allows different pipeline stages to process different inputs concurrently. We refer to a configured sequence of operations executed on the array as a kernel.

The In-Memory Accelerator eXtension (IMAX) is a CGLA-based accelerator. This study uses IMAX3, a type of IMAX accelerator.

Prior studies have implemented and evaluated computational kernels on IMAX for LLM inference~\cite{llm_e2e}, image generation with Stable Diffusion~\cite{stable_diffusion}, speech recognition with Whisper~\cite{whisper}, U-Nets~\cite{unet}, and graph neural networks~\cite{imax_spmm}. Further examples include approximate nearest-neighbor search~\cite{imax_knn}, FFT~\cite{imax}, and digital predistortion for wireless communication~\cite{imax_dpd}, demonstrating its applicability to diverse applications.

Two features are particularly important for accelerating computation on IMAX:
\begin{enumerate}
\item \textit{Overlapping DMA transfers with computation:} Dividing LMM into two buffer regions allows computation on data in one region while DMA transfers the next input into the other, reducing the waiting time associated with data transfers.
\item \textit{Reusing data across kernels:} Keeping shared input data and intermediate results needed by subsequent kernels in LMM reduces transfers between the accelerator and main memory.
\end{enumerate}

\section{Implementation}\label{sec:implementation}
\subsection{Overall approach}
Following the shape-specific approach used in FCL and VAMP, we organize collision checking on IMAX3 by obstacle shape. We consider a Franka Emika Panda seven-degree-of-freedom (7-DoF) robot arm in environments derived from the \texttt{box\_panda} dataset of MotionBenchMaker~\cite{motionbenchmaker}. The environments used in this study contain six cuboids and one finite cylinder, motivating kernels for sphere--cuboid and sphere--cylinder collision tests.

\begin{figure*}[t]
\centering
\includegraphics[width=\textwidth]{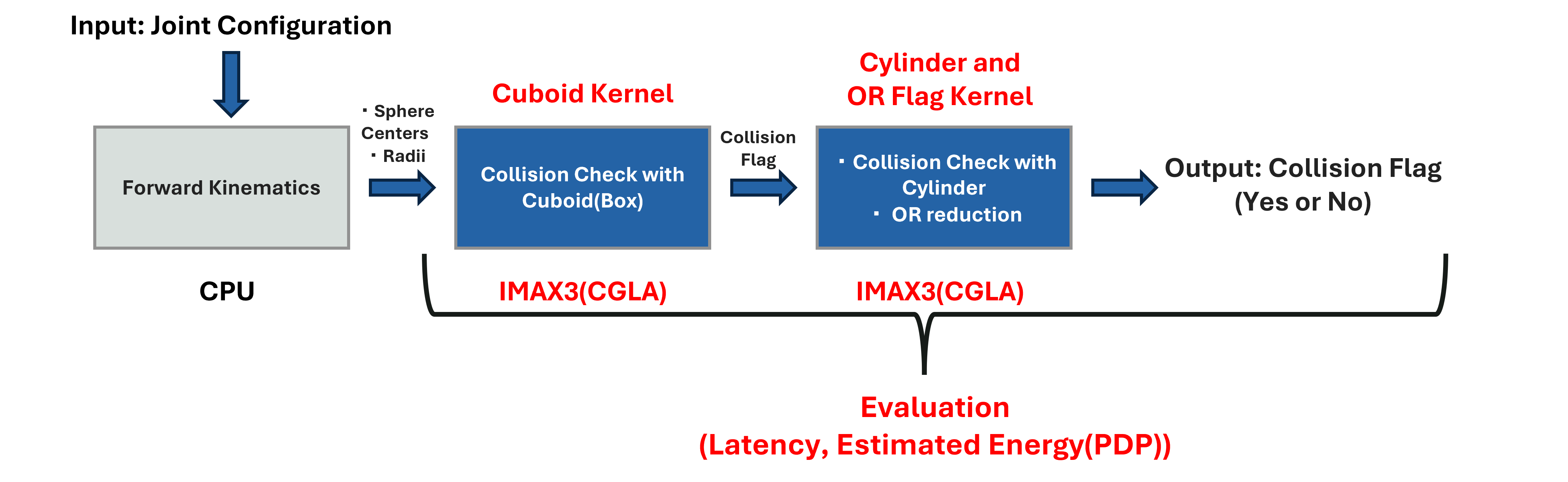}
\caption{Overall collision-checking process using IMAX3.}
\label{fig:flow}
\end{figure*}

Figure~\ref{fig:flow} shows the overall process. Forward kinematics first determines the world-coordinate centers of the spheres approximating the robot at each candidate configuration. IMAX3 receives these centers and sphere radii, together with obstacle positions, orientations, and dimensions. The Cuboid Kernel tests the robot spheres against the cuboids. The Cylinder and OR Flag Kernel then tests the same spheres against the cylinder and combines the cuboid and cylinder results by Boolean OR. It outputs one collision flag per configuration, indicating whether any robot sphere intersects an obstacle.

Our implementation uses four optimizations: retaining shared data in LMM, fusing cylinder checking with OR reduction, overlapping DMA transfers with computation, and combining 64-bit loads with two-element FP32 operations. The following subsections explain how each optimization reduces data movement or processing overhead.

\subsection{Retaining sphere data and collision flags in LMM}
Both kernels use the same sphere coordinates, and the final OR reduction requires the cuboid collision results. Retaining these data in LMM eliminates their transfer through main memory between kernels. Each lane processes its assigned configurations in chunks of up to 256 configurations, together with their sphere records.

For sphere $s$ in configuration $i$, the input record contains its world-coordinate center $c_{i,s}\in\R^3$ and radius $r_s$. The Cuboid Kernel reads these records and produces a combined cuboid-intersection flag $B_{i,s}$ for each sphere. The sphere records remain in the input LMM, while the flags are stored in a separate LMM.

IMAX3 supports kernel reconfiguration while preserving LMM contents. We assign matching LMM locations to the two kernels so that the Cylinder and OR Flag Kernel can directly reuse the sphere records and cuboid flags. The current chunk's data remain resident until both kernels have consumed them, and the final configuration flags are returned to main memory.

\subsection{Fusing cylinder checking and OR reduction}
Combining cylinder checking and OR reduction reduces the number of kernel launches and configuration transfers. A separate OR kernel would also require another traversal of the per-sphere collision results. We instead accumulate these results during cylinder checking, completing each chunk with two kernels.

Let $N$ be the number of configurations, $S$ the number of robot spheres, and $M$ the number of obstacles. With obstacles $O_j$ fixed within a scene, the required output is
\begin{equation}
 b_i=\bigvee_{s=1}^{S}\bigvee_{j=1}^{M}
 \hit(c_{i,s},r_s,O_j),\qquad i=1,\ldots,N.
 \label{eq:batch}
\end{equation}

The Cylinder and OR Flag Kernel combines each cylinder-intersection result with the retained cuboid flag $B_{i,s}$ and accumulates their OR across the spheres of configuration $i$. The accumulator uses PE feedback and is initialized at each configuration boundary. Once all spheres have been processed, the kernel stores the final flag $b_i$. This fusion reduces the kernel count from three to two per chunk and removes the separate aggregation pass.

\subsection{Overlapping DMA transfers for the next chunk with computation}
To reduce input-transfer waiting time, we use double buffering to load the next chunk while processing the current chunk. The input LMM is divided into buffers A and B. During Cuboid Kernel execution for chunk $k$, DMA loads chunk $k+1$ into the other buffer. The current buffer remains occupied through Cylinder and OR Flag Kernel execution, and each chunk waits for its input transfer before use. Final-output drainage is synchronous.

\begin{figure}[t]
\centering
\includegraphics[width=\columnwidth]{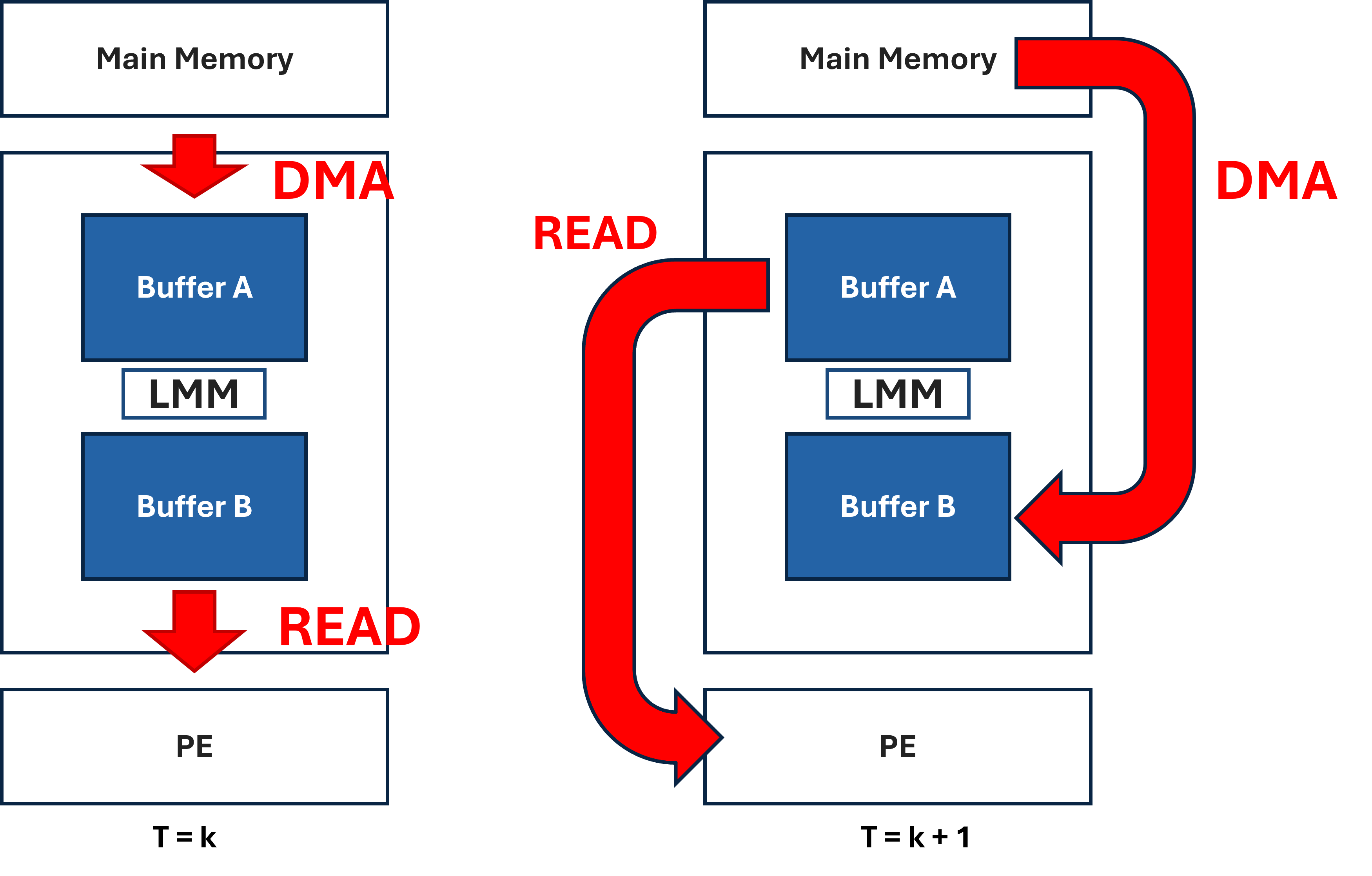}
\caption{Double buffering within one input LMM. DMA fills one buffer while PEs read the other; their roles alternate between chunks. Inputs remain available until the Cylinder and OR Flag Kernel completes.}
\label{fig:timeline}
\end{figure}

Figure~\ref{fig:timeline} illustrates this alternating use of the input buffers. The two buffers separate the lifetime of the current chunk from the next input transfer, combining cross-kernel reuse with DMA prefetching.

Double buffering the sphere inputs for 256 configurations per chunk requires 480 KiB per lane, fitting within the 512 KiB input LMM.

\subsection{Using 64-bit loads and two-element FP32 operations}
We exploit both 64-bit data loading and two-element FP32 arithmetic to evaluate two sphere--obstacle pairs together. The \texttt{OP\_LDR} instruction loads a 64-bit word containing two 32-bit values from LMM. We arrange the loaded values and obstacle parameters so that the two FP32 halves carry independent collision tests: one sphere against two cuboids in the Cuboid Kernel, and two spheres against one cylinder in the Cylinder and OR Flag Kernel.

Both kernels first transform sphere centers into obstacle-local coordinates. For obstacle translation $t_j$ and rotation $R_j$, the transformed center is
\begin{equation}
 u=R_j^{\mathsf T}(c_{i,s}-t_j).
 \label{eq:local}
\end{equation}

\subsubsection{Cuboid Kernel}
The sphere coordinates are replicated into both FP32 halves, while the corresponding parameters of two cuboids occupy separate halves. The coordinate transforms and intersection tests therefore evaluate one sphere against two cuboids in parallel. Three such pairs cover the six cuboids, and their results are combined into the retained cuboid flags. For cuboid half-extents $h=(h_x,h_y,h_z)$, each test computes $d_k=\max(|u_k|-h_k,0)$ for $k\in\{x,y,z\}$ and evaluates
\begin{equation}
 d_x^2+d_y^2+d_z^2\leq r_s^2.
 \label{eq:box}
\end{equation}

\subsubsection{Cylinder and OR Flag Kernel}
Here, the cylinder parameters are shared by both FP32 halves, and the sphere data differ. Four 64-bit loads read two sphere records from the host array-of-structures layout; PE selection and logical operations pack corresponding components into pairs such as $[x_A,x_B]$. The host duplicates the last sphere of each 59-sphere configuration to obtain 60 records, giving 30 iterations per configuration. Boolean OR preserves the collision result under this duplication.

For a solid cylinder of radius $R_c$, half-height $h_c$, and local axis $z$, write the transformed sphere center from Eq.~\eqref{eq:local} as $u=(x,y,z)$. Define $\rho=\sqrt{x^2+y^2}$ and $d_z=\max(|z|-h_c,0)$. The sphere intersects the cylinder when
\begin{equation}
 \max(\rho-R_c,0)^2+d_z^2\leq r_s^2.
 \label{eq:cylinder-distance}
\end{equation}
The radial and axial terms measure distance to the solid cylinder, including its flat caps. As in the box test, contact counts as collision.

The cylinder test in Eq.~\eqref{eq:cylinder-distance} is reformulated as multiplication, addition, and comparisons for the PE pipeline. We compute $\rho^2=x^2+y^2$ directly and define
\begin{equation}
 q=r_s^2-d_z^2,\qquad a=\rho^2-R_c^2-q.
\end{equation}
The resulting predicate is
\begin{equation}
 \hit_{\rm cyl}=(q\geq0)\ \land\
 \left[(a\leq0)\ \lor\ (a^2\leq4R_c^2q)\right].
 \label{eq:cylinder}
\end{equation}
For $q\geq0$, the original test requires $\rho\leq R_c+\sqrt{q}$. Squaring gives $a\leq2R_c\sqrt{q}$. A nonpositive $a$ satisfies this condition; for positive $a$, squaring again gives the final comparison. The $q\geq0$ guard handles the axial limit. This reformulation replaces square-root evaluation with arithmetic and comparisons.

Algorithm~\ref{alg:paired-cylinder} summarizes the Cylinder and OR Flag Kernel for one configuration. Bold symbols contain two sphere entries; coordinate transforms and the predicate operate on both entries in parallel. The cuboid flags are read from LMM, and the final flag is accumulated across sphere pairs.

\begin{figure}[t]
\hrule\smallskip
\refstepcounter{paperalgorithm}\label{alg:paired-cylinder}
{\raggedright\noindent\textbf{Algorithm \thepaperalgorithm: Cylinder and OR Flag Kernel}\par}
\begin{algorithmic}[1]
\REQUIRE Retained sphere records and cuboid flags for $i$; cylinder geometry
\ENSURE Configuration flag $b_i$ in LMM
\STATE $b_i\leftarrow\mathrm{false}$
\FORALL{sphere pairs $(s_A,s_B)$ in configuration $i$}
 \STATE $(\mathbf{c},\mathbf{r},\mathbf{B})\leftarrow\operatorname{Pack}_2(\operatorname{LoadLMM}(i,s_A,s_B))$
 \STATE $\mathbf{u}\leftarrow\operatorname{LocalTransform}(\mathbf{c})$ \hfill[Eq.~\eqref{eq:local}]
 \STATE $\mathbf{H}\leftarrow\hit_{\rm cyl}(\mathbf{u},\mathbf{r})$ \hfill[Eq.~\eqref{eq:cylinder}]
 \STATE $b_i\leftarrow b_i\lor B_A\lor B_B\lor H_A\lor H_B$
\ENDFOR
\STATE $\operatorname{StoreLMM}(b_i)$
\end{algorithmic}
\smallskip\hrule
\end{figure}

\section{Evaluation}\label{sec:method}
We execute the collision-checking implementation described in the previous section on an IMAX3 prototype implemented on the Versal VPK180 FPGA, measure its latency, and estimate its energy consumption. Based on these measurements, we also project the latency and energy consumption of a 28 nm ASIC implementation of IMAX3. We compare these results with the NEON and CUDA implementations and the general-purpose collision-checking library FCL on the same collision-checking task.

\subsection{Experimental Setup}
\begin{figure}[!t]
\centering
\includegraphics[width=\columnwidth]{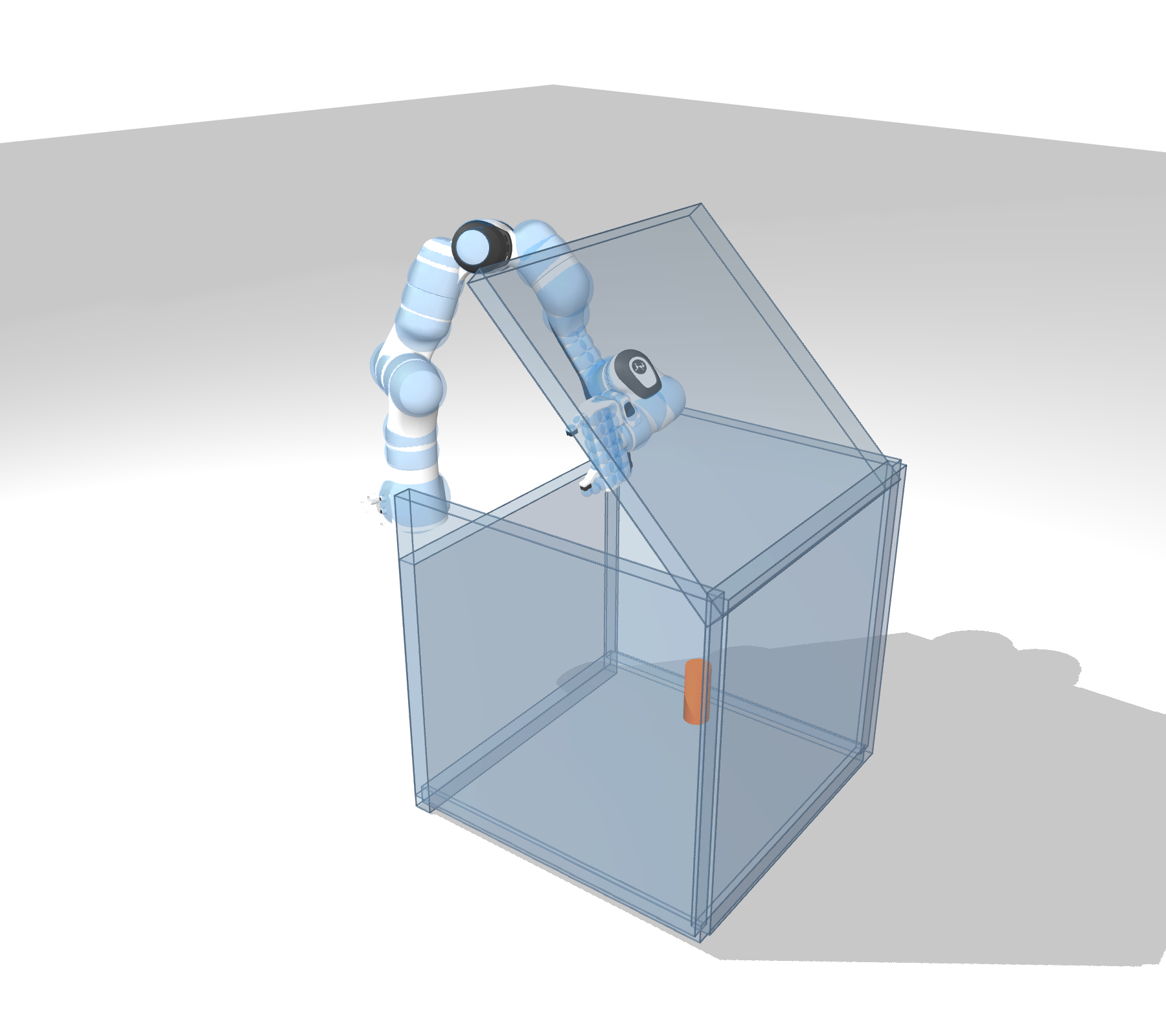}
\caption{Franka Emika Panda approximated by 59 spheres in scene0001 of \texttt{box\_panda}, with six cuboid obstacles and one finite cylinder.}
\label{fig:scene}
\end{figure}

We use scene0001 from MotionBenchMaker's \texttt{box\_panda} dataset~\cite{motionbenchmaker}, which contains six cuboids and one finite cylinder. We generate 10,000 configurations of the Franka Emika Panda by independently sampling each joint angle uniformly within its limits, using NumPy PCG64 with seed 1. In its Panda evaluation on MotionBenchMaker, Global Tensor Motion Planning (GTMP) uses two layers of 30 configurations and probes ten points along each connecting edge~\cite{gtmp}. These settings imply $30\times30\times10=9{,}000$ collision-checking points between the two layers per sampled graph. To evaluate collision checking at this scale, we use 10,000 configurations, also taking the evaluation sample count in VAMP-MR as a reference~\cite{vamp_mr}. The robot is approximated by 59 spheres from the VAMP URDF~\cite{vamp_model}, as illustrated in Fig.~\ref{fig:scene}. Sphere centers are computed in advance by forward kinematics and shared by all implementations. IMAX3, NEON, and CUDA use FP32 arithmetic; their collision flags are checked against an independent CPU reference implementation using the common inputs converted to FP64. All 10,000 flags agree with the reference.

Table~\ref{tab:platforms} summarizes the platforms. We select the Cortex-A72 and Jetson AGX Orin as CPU and GPU platforms for edge computing, consistent with our focus on onboard robot computation. NEON and FCL run on the Cortex-A72 host used by IMAX3; CUDA runs on a separate Jetson AGX Orin. The three custom implementations use the same FP32 sphere--obstacle predicates, with FMA contraction disabled and CUDA fast math disabled. FCL 0.7.0 uses single-precision shape data and double-precision calculations inside libccd. We use FCL broad-phase queries with an obstacle search structure; its flags also agree with the FP64 reference on all 10,000 configurations.

The IMAX3 FPGA prototype in Fig.~\ref{fig:system} provides two lanes, each with 64 stages and 512 KiB per LMM. Two host threads drive the lanes, which share external memory and process separate configuration batches. DMA transfers data between host memory and LMM.

\begin{table*}[t]
\caption{Evaluation configurations. IMAX3 (28 nm) is projected from the FPGA measurements.}
\label{tab:platforms}
\centering\footnotesize
\setlength{\tabcolsep}{2pt}
\begin{tabular*}{\textwidth}{@{\extracolsep{\fill}}lllcrlr@{}}
\toprule
\textbf{Device} & \textbf{CPU} & \shortstack{\textbf{Parallel}\\\textbf{resources}} & \shortstack{\textbf{Process}\\\textbf{node}} & \shortstack{\textbf{Operating}\\\textbf{frequency (MHz)}} & \textbf{Memory}\textsuperscript{a} & \shortstack{\textbf{Power}\textsuperscript{b}\\\textbf{(W)}}\\\midrule
\textbf{Arm Cortex-A72 (CPU)} & -- & 2 active CPU cores & 7\,nm & 1400 & 8\,GiB LPDDR4 & 1.50\\
\textbf{Jetson AGX Orin (GPU)} & -- & 2048 CUDA cores & -- & 930 & 64\,GB LPDDR5 & 60.00\\
\textbf{IMAX3 (on Versal)} & Cortex-A72 & \shortstack[l]{2 lanes\\64 stages/lane} & 7\,nm & 145 & 8 + 4\,GiB LPDDR4 & 180.00\\
\textbf{IMAX3 (28 nm)} & Cortex-A72 & \shortstack[l]{2 lanes\\64 stages/lane} & 28\,nm & -- & -- & 47.70 / 52.80\\\bottomrule
\end{tabular*}
\par\smallskip
\begin{minipage}{\textwidth}
\textsuperscript{a} FPGA memory comprises 8\,GiB for the OS and 4\,GiB for DMA; each LMM has a capacity of 512\,KiB.\\
\textsuperscript{b} Reference powers for energy estimation. FPGA and ASIC powers follow~\cite{stable_diffusion}. ASIC values are per lane: 47.70\,W for the 46-unit Cuboid Kernel and 52.80\,W for the 51-unit Cylinder and OR Flag Kernel. Host active/idle powers are 1.50/0.25\,W.
\end{minipage}
\end{table*}

\begin{figure*}[t]
\centering
\begingroup
\footnotesize
\captionof{table}{Performance comparison. $\downarrow$: lower is better; $\uparrow$: higher is better; bold: best. ASIC results and all PDP values are estimated.}
\label{tab:results}
\setlength{\tabcolsep}{4pt}
\begin{tabular*}{\textwidth}{@{\extracolsep{\fill}}llrrr@{}}
\toprule
\textbf{Device} & \textbf{Implementation} & \textbf{Latency $\downarrow$ (ms)} & \shortstack{\textbf{Throughput $\uparrow$}\\\textbf{(M configurations/s)}} & \textbf{PDP $\downarrow$ (mJ)}\\\midrule
\textbf{Arm Cortex-A72} & NEON & 20.34 & 0.49 & \textbf{30.51}\\
\textbf{Jetson AGX Orin} & CUDA & \textbf{1.50} & \textbf{6.67} & 89.90\\
\textbf{Arm Cortex-A72} & FCL & 77.68 & 0.13 & 116.51\\\midrule
\textbf{IMAX3 (on Versal)} & This work & 18.88 & 0.53 & 2753.28\\
\textbf{IMAX3 (28 nm)} & This work & 7.20 & 1.39 & 354.94\\\bottomrule
\end{tabular*}
\endgroup
\par\vspace{12pt}
\centering
\definecolor{resultnavy}{RGB}{35,64,104}
\begin{minipage}{0.49\textwidth}
\centering
\begin{tikzpicture}
\begin{axis}[
 width=\linewidth,height=5.5cm,
 ybar,bar width=26pt,bar shift=0pt,
 every axis plot/.append style={line width=0.6pt},
 xmin=0.4,xmax=4.6,ymin=0,ymax=90,
 xtick={1,2,3,4},
 xticklabels={NEON,CUDA,FCL,IMAX3\\(28nm)},
 xticklabel style={align=center,font=\scriptsize},
 ylabel={Latency (ms)},title={(a) E2E latency $\downarrow$},
 ymajorgrids,grid style={gray!25},axis on top=false,
 tick label style={font=\footnotesize},
 label style={font=\footnotesize},title style={font=\footnotesize},
 nodes near coords,
 every node near coord/.append style={font=\scriptsize,
 /pgf/number format/fixed,/pgf/number format/precision=2,
 /pgf/number format/fixed zerofill}]
\addplot[fill=resultnavy,draw=resultnavy!80!black] coordinates {
 (1,20.337906) (2,1.498285) (3,77.6760455)};
\addplot[fill=orange!80,draw=orange!70!black] coordinates {(4,7.19633925)};
\end{axis}
\end{tikzpicture}
\end{minipage}\hfill
\begin{minipage}{0.49\textwidth}
\centering
\begin{tikzpicture}
\begin{axis}[
 width=\linewidth,height=5.5cm,
 ybar,bar width=26pt,bar shift=0pt,
 every axis plot/.append style={line width=0.6pt},
 xmin=0.4,xmax=4.6,ymin=0,ymax=400,
 xtick={1,2,3,4},
 xticklabels={NEON,CUDA,FCL,IMAX3\\(28nm)},
 xticklabel style={align=center,font=\scriptsize},
 ylabel={Estimated PDP (mJ)},title={(b) PDP $\downarrow$},
 scaled y ticks=false,
 ymajorgrids,grid style={gray!25},axis on top=false,
 tick label style={font=\footnotesize},
 label style={font=\footnotesize},title style={font=\footnotesize},
 nodes near coords,
 every node near coord/.append style={font=\scriptsize,
 /pgf/number format/fixed,/pgf/number format/precision=2,
 /pgf/number format/fixed zerofill}]
\addplot[fill=resultnavy,draw=resultnavy!80!black] coordinates {
 (1,30.506859) (2,89.8971) (3,116.51406825)};
\addplot[fill=orange!80,draw=orange!70!black] coordinates {(4,354.93514811315)};
\end{axis}
\end{tikzpicture}
\end{minipage}
\caption{Latency and estimated PDP comparison. $\downarrow$: lower is better. IMAX3 (28nm) results are projected for 28 nm.}
\label{fig:results-bars}
\end{figure*}

NEON processes four spheres per SIMD operation with configuration-level early exit. CUDA 13.2 assigns one configuration to each thread, using 128 threads per block on the GPU in MAXN mode.

\subsection{Latency Measurement and Energy Estimation}\label{sec:energy-model}
For the evaluation scope shown in Fig.~\ref{fig:flow}, we measure end-to-end (E2E) latency from precomputed sphere data in host memory to collision flags returned to the host, including data preparation, transfers, and execution. We report medians from ten profiled trials for IMAX3 after two warm-up runs, and three sets of 100 trials each for NEON, CUDA, and FCL, with ten warm-up runs before each set. The FPGA evaluation and ASIC projection use the same IMAX3 trials. We report batch energy as the power--delay product (PDP), calculated per trial before taking the median.

Energy is estimated from the timed intervals and reference powers in Table~\ref{tab:platforms}. The CPU assumption of 1.50 W for two cores follows Humrick's reported 0.75 W per core at 16 nm and 2.50 GHz~\cite{humrick2016}, applied here as a reference for our 7 nm, 1.40 GHz host. For the Jetson AGX Orin running in MAXN mode, we assume a reference power of 60 W. FPGA and ASIC power estimates follow prior CGLA evaluation~\cite{stable_diffusion}. The ASIC power model is based on logic synthesis using Synopsys Design Compiler with a TSMC 28 nm process library and an assumed switching activity of 10\%. ASIC latency is estimated by scaling the kernel execution time measured on the FPGA according to the assumed frequency ratio and adding the host processing time and transfer time outside the kernel execution intervals. We apply 47.70 W per lane to the Cuboid Kernel and 52.80 W to the Cylinder and OR Flag Kernel over their profiled non-ARM intervals, summing both lanes' energies and adding the host contribution.

\subsection{Results}\label{sec:results}
Table~\ref{tab:results} summarizes performance, and Fig.~\ref{fig:results-bars} compares latency and estimated PDP. Throughput is the batch size divided by median E2E latency. The IMAX3 FPGA implementation achieves a $1.08\times$ speedup over the NEON implementation and a $4.12\times$ speedup over FCL.

Under the stated model, the 28 nm ASIC projection reduces both latency and PDP relative to the FPGA, reaching 7.20 ms and 354.94 mJ. Its projected latency corresponds to a $2.83\times$ speedup over NEON. The CUDA implementation achieves still lower latency and PDP than the projected ASIC, while NEON has the lowest PDP among the evaluated implementations.

\section{Discussion}\label{sec:discussion}
\subsection{Potential for Motion-Planning Acceleration}
CPU-based collision checking is widely used in robot motion planning, with FCL providing general-purpose queries and VAMP accelerating geometric computations through SIMD~\cite{fcl,vamp}. For the 10,000-configuration workload motivated by prior studies, the IMAX3 FPGA implementation achieves lower latency than both FCL and the NEON implementation. The 28 nm ASIC projection further increases the speedup over NEON to $2.83\times$. These results support the potential of CGLA architectures as collision-checking accelerators within robot motion planners. Integrating this implementation with trajectory generation would allow its contribution to overall planning time to be evaluated.

The CUDA implementation achieves lower latency and estimated PDP than the projected IMAX3 ASIC. Under the current energy model, matching the GPU's PDP would require reducing accelerator kernel power by 76.03\%, to approximately one quarter of its current value, with projected latency and host power held fixed. This provides a quantitative target for future power optimization, including evaluation in a more advanced process technology. The present projection uses kernel-specific active power; incorporating accelerator power outside the recorded kernel intervals would further refine this assessment.

\subsection{Component Analysis}
Table~\ref{tab:components} evaluates the four optimizations described in Section~\ref{sec:implementation}. Retaining sphere data and collision flags in LMM is compared with DDR transfers while fusion is enabled; fusing cylinder checking and OR reduction is compared with separate OR reduction while LMM retention is enabled. Overlapping DMA transfers for the next chunk with computation is compared with synchronous loading using the same double buffering. For 64-bit loads and two-element FP32 operations, two-sphere processing is compared with one-sphere processing using the same 60-sphere padding.

\begin{table}[!t]
\caption{Effect of implementation optimizations on median latency of IMAX3 (on Versal).}
\label{tab:components}
\centering\footnotesize
\setlength{\tabcolsep}{2pt}
\renewcommand{\arraystretch}{1.15}
\begin{tabular*}{\columnwidth}{@{\extracolsep{\fill}}>{\raggedright\arraybackslash}p{0.36\columnwidth}rrrr@{}}
\toprule
\textbf{Optimization} & \shortstack{\textbf{Baseline} $\downarrow$\\\textbf{(ms)}} & \shortstack{\textbf{Variant} $\downarrow$\\\textbf{(ms)}} & \shortstack{\textbf{Time}\\\textbf{reduction} $\uparrow$\\\textbf{(\%)}} & \textbf{Speedup} $\uparrow$\\
\midrule
Retaining sphere data and collision flags in LMM & 28.88 & 24.67 & 14.58 & $1.17\times$\\
Fusing cylinder checking and OR reduction & 34.24 & 24.67 & 27.95 & $1.39\times$\\
Overlapping DMA transfers for the next chunk with computation & 24.64 & 22.83 & 7.35 & $1.08\times$\\
Using 64-bit loads and two-element FP32 operations & 23.49 & 18.87 & 19.68 & $1.24\times$\\
\midrule
LMM retention with separate sequential OR reduction & 31.97 & 34.24 & $-7.10$ & $0.93\times$\\
\midrule
Overall: initial to final implementation & 31.97 & 18.87 & 40.97 & $1.69\times$\\
\bottomrule
\end{tabular*}
\par\smallskip
\begin{minipage}{\columnwidth}
Each row uses its own baseline.
\end{minipage}
\end{table}

The component comparisons show that both data movement and arithmetic parallelism contribute to lower latency. Their effects also depend on how the kernels are organized. Retaining intermediate data in LMM while performing OR reduction sequentially in a separate kernel reduced transfer volume from 37.84 MB to 9.52 MB, but increased E2E latency from 31.97 ms to 34.24 ms relative to the initial implementation. Fusing cylinder checking and OR reduction then reduced latency to 24.67 ms while maintaining the same transfer volume. These results highlight the importance of jointly designing local-memory placement, kernel boundaries, and arithmetic parallelism.

Across the development measurements, E2E latency falls from 31.97 ms for the initial implementation to 18.87 ms for the final implementation, a 40.97\% reduction ($1.69\times$ speedup). This initial-to-final comparison uses separate measurement series. Through collision checking, this study demonstrates and evaluates implementation strategies that exploit local memory and dataflow on a CGLA. These strategies provide guidance for mapping other applications that share data across kernels and repeatedly perform independent computations.

\section{Conclusion and Future Work}\label{sec:conclusion}
This study presents the first implementation and evaluation of batched robot collision checking on a CGLA. The IMAX3 FPGA implementation achieves lower latency than FCL and the NEON implementation under the evaluated conditions. Comparing the 28 nm ASIC projection with the CUDA implementation also establishes a kernel-power reduction target for achieving comparable PDP.

Controlled comparisons of the optimizations show that realizing the benefit of reduced transfers through local-memory retention requires jointly designing the placement and parallelism of subsequent computations. This finding provides guidance for mapping other applications that share data across kernels onto a CGLA.

Future work will integrate and accelerate IK, trajectory generation, and collision checking on a CGLA, and compare the resulting system with parallel motion-generation systems such as cuRobo~\cite{curobo}, using matched functionality and inputs and outputs. We will also evaluate motion generation under additional constraints, including joint velocity, acceleration, and torque limits.

\section*{Acknowledgment}
This work was supported by the JST-ALCA-Next Program (Grant Number JPMJAN23F4) and JSPS KAKENHI (Grant No. 22H00515). We also acknowledge the activities of VDEC, The University of Tokyo, in collaboration with NIHON SYNOPSYS G.K.
\bibliographystyle{IEEEtran}
\bibliography{references}
\end{document}